\documentclass[11pt,a4paper]{article}
\pdfoutput=1

\usepackage[utf8]{inputenc}
\usepackage[T1]{fontenc}
\IfFileExists{lmodern.sty}{\usepackage{lmodern}}{}
\usepackage[british]{babel}
\usepackage{microtype}

\usepackage[a4paper,margin=25mm]{geometry}
\usepackage{setspace}
\usepackage{parskip}
\usepackage{amsmath,amssymb}
\usepackage{booktabs}
\usepackage{tabularx}
\usepackage{placeins}
\usepackage{array}
\usepackage{ragged2e}
\usepackage{caption}
\usepackage{graphicx}
\graphicspath{{figures/}}
\usepackage{enumitem}
\setlist{nosep,leftmargin=*}
\usepackage{xcolor}
\usepackage{colortbl}
\usepackage{float}

\usepackage{lineno}

\usepackage[numbers,sort&compress]{natbib}
\usepackage[colorlinks=true,linkcolor=black,citecolor=black,urlcolor=blue!60!black,breaklinks=true]{hyperref}
\hypersetup{pdftitle={AI-Moderated Patient Interviews at Scale: A New Methodology for Real-World Evidence},
            pdfauthor={Jonas Witt; Neven Borak; Lorenzo Famiglini; Lev Petrov}}
\usepackage{xurl}

\newcommand{\state}[1]{\textsc{\small #1}}
\newcolumntype{L}[1]{>{\RaggedRight\arraybackslash}p{#1}}

\title{\textbf{AI-Moderated Patient Interviews at Scale:\\A New Methodology for Real-World Evidence}}

\author{\normalsize Jonas Witt MD, Neven Borak PhD, Lorenzo Famiglini PhD and Lev Petrov PhD\\[0.3em]
{\small\itshape mama health technologies GmbH, Potsdam, Germany}}

\date{}

\begin{document}
\maketitle

\begin{abstract}
\noindent Evidence from patients' own words shows how a disease and its treatment affect daily life in ways that clinical records rarely capture. Recruited-panel interviews reach few patients, social media listening does not allow researchers to ask questions and structured patient platforms are built around predefined items. We describe a methodology for collecting longitudinal real-world data through on-demand interviews conducted by a large language model. Patients personalise an AI health companion by telling their story in their own language and receive educational content in return. A mechanism we call the Focus Graph keeps the interview state outside the model and decides what may be asked next and when the interview is complete. A retrospective phase captures the patient's history and a prospective phase follows the journey as new events occur. Narratives are de-identified and converted into a versioned log of events, each linked to the text it was extracted from and results are shared only as anonymised aggregates. Over sixty thousand patients and caregivers have used the platform across more than ten languages and more than twenty disease areas to date.
\end{abstract}

\newpage

\section{Introduction}
\label{sec:intro}

Across the lifecycle of medical products, real-world data (RWD) and the real-world evidence (RWE) derived from them have gained considerable traction in recent years. Life science companies use such evidence to guide their own decisions, from development strategy and trial design to market access \citep{dagenais2022rwe}, and regulators in the United States and Europe have set out how it can inform theirs, from the approval of new indications to the monitoring of safety \citep{fda2018rwe,ema2020bigdata}. To date, these data have come mainly from registries, electronic health records and insurance claims \citep{flynn2022maa}. Yet the patient's own account carries information that clinician observation alone does not reliably capture, as research on patient-reported outcomes has shown \citep{basch2010missing,fda2009pro}, and regulatory guidance on patient-focused drug development now explicitly asks for comprehensive and representative patient input \citep{fda2020pfdd1}. Companies need the same input to find unmet needs, to map patient journeys and to design patient services.

Medicine is becoming progressively more personalised \citep{collins2015precision,topol2014individualised}. Diseases are divided into an ever-increasing number of subtypes and indications are partially guided by complex panels of biomarkers, so patients with the same diagnosis can follow dramatically different paths. Most studies of saturation in qualitative interviews examined relatively homogeneous groups with narrowly defined aims \citep{hennink2022saturation}, so their sample sizes give limited guidance for studies that span several patient groups.

The recruited-panel interview with a paid human moderator is a standard method of qualitative patient research. Its sample sizes are small and a single session per patient captures what the patient recalls on that day and cannot follow their journey over time.

Conversational agents based on artificial intelligence (AI) have long been studied for health-related data collection, but before large language models (LLMs) their dialogue had to be authored in advance and the evidence for them was weak \citep{laranjo2018,abdalrazaq2020}. LLMs removed the rigid upfront authoring constraint. LLM-based interviewers now hold open-ended conversations in many languages and have been evaluated for diagnostic history-taking and for qualitative research at scale \citep{tu2025amie,tao2026prea,chopra2023qualitative,geiecke2024conversations} and LLM-based personal health agents can even answer an individual's health questions from their own wearable and medical-record data \citep{heydari2026pha}. An open-ended interview has therefore become a possibility even across diseases and languages.

This paper presents the methodology behind an operational patient platform built by \textit{mama health} for collecting longitudinal real-world data from patients across many disease areas, languages and countries. Patients use the platform as an AI health companion that answers questions about their condition and an interview conducted by the companion personalises it. The methodology improves upon prior conversational-agent work in health research in how it motivates patients, steers the interview, follows patients over time and protects their data.

The evidence that our platform produces is inherently different from that of recruited panels and of routinely collected data. Every data point comes from what the patient, or a caregiver writing on their behalf, chose to share, including experiences that patients may not share with their clinicians. Patients tell their story in typed text or voice messages, add medical documents and return to extend it over time. A disease area has one set of topics in every country and language and a patient's answers decide which of them apply. What a patient reports beyond these topics can also be extracted. The de-identified narrative is converted into a log of events, each linked to the de-identified text it was extracted from and analysis variables are derived from this log. Due to this design, subgroups defined by country, gender, age or treatment history can therefore be compared within one dataset without linking records held in separate national health-data systems. Fine-grained comparisons remain bounded by the number of patients in each subgroup, by the composition of the platform cohort in each country and by the minimum numbers of patients required for released outputs.

This paper makes transparent how the platform collects, protects and structures patient data, so that readers can judge the evidence derived from it. It is also the methodological foundation for a series of disease-specific observational studies based on platform data, each of which reports its own cohort, vocabulary and analysis.

\section{Background and Positioning}
\label{sec:background}

The source of evidence determines which parts of a patient's experience researchers can observe. A clinical record mostly captures the patient's interactions with the healthcare system, whereas the patient's account can also describe what happened before they sought care and between visits, their perspective on the process and experience. Additionally, the medium through which the patient's account is gathered introduces a strong bias regarding the coverage of the patient journey.

\subsection{Health-system records capture only part of the patient journey}

Regulators distinguish real-world data (RWD), which are data on patient health status and the delivery of healthcare collected from routine sources, from real-world evidence (RWE), the clinical evidence about the usage and potential benefits or risks of a medical product that is derived from analysing RWD \citep{fda2018rwe,sherman2016rwe}. Data that patients generate themselves fall within this definition: the framework of the US Food and Drug Administration lists patient-generated data, including from in-home-use settings and data gathered from mobile devices among its examples of real-world data \citep{fda2018rwe}. A joint task force of the International Society for Pharmacoeconomics and Outcomes Research and the International Society for Pharmacoepidemiology has published good-practice recommendations for RWD studies \citep{berger2017rwe}.

Evidence on how patients use treatments, which side effects they experience, why they switch or stop and what burden treatment places on them is evidence about the usage, benefits and risks of medical products and so falls under real-world evidence as the regulators define it \citep{fda2018rwe,sherman2016rwe}. Life science companies also draw on evidence about the wider patient journey, such as time to diagnosis, access to specialist care and the burden of disease, for decisions across development, market access and patient support. Regulators ask for this wider evidence as patient experience data: data on the physical and psychosocial impact of a disease and its treatment and on patients' preferences, which may be collected by patients, researchers and manufacturers alike \citep{fda2020pfdd1}.

Most RWE methodology to date concerns structured sources: claims, electronic health records, registries and prospective observational cohorts. The patient-reported outcomes literature provides validated instruments and rigorous guidance on their development \citep{fda2009pro,patrick2011pro1,patrick2011pro2}, but these instruments are administered through survey channels and are not designed for open-ended, longitudinal, conversational data collection.

Healthcare providers routinely collect and store patient records: encounters, diagnostic codes, prescriptions and test results. However, much of what patients experience, including symptoms before the first consultation, the burden of treatment and the reasons for stopping it, is recorded incompletely or not at all. In drug-safety reporting, for example, clinicians miss or underrate symptoms that patients report themselves \citep{basch2010missing}. Some of it never reaches the clinician: in two large online surveys in the United States, most respondents reported having withheld medically relevant information from a clinician, most often disagreement with a recommendation or not understanding instructions and commonly because they did not want to be judged or lectured \citep{levy2018nondisclosure}. Experience of this kind can only be collected by asking patients directly.

Routinely collected data are also heavily biased by health system. European regulators have described healthcare data that are often siloed by country, language, region, hospital and even department and that are heterogeneous because healthcare systems, national guidelines, terminologies and clinical practice differ \citep{ema2020bigdata}. Comparing the journeys of similar patients across countries therefore requires access to separate national sources and their harmonisation before analysis can begin.

\subsection{Established approaches trade depth against scale}

For a recruited-panel depth interview, a fieldwork agency identifies and screens patients against quotas, schedules a synchronous interview with a paid human moderator and delivers a recording and transcript. Standards for the conduct of such research are maintained by industry bodies including the European Pharmaceutical Market Research Association and the Market Research Society \citep{ephmra,mrscode}. The method offers depth, established quality standards and a clear ethical framework. Its constraints are structural: samples of a handful to a few dozen patients and rarely above one hundred, geographic reach bounded by recruiter networks, business-hour scheduling and typically a single session per patient. Samples of this size can reach thematic saturation in a homogeneous group, typically within 9 to 17 interviews \citep{guest2006interviews,hennink2022saturation}, but they do not support comparisons between subgroups or countries.

Social media listening, increasingly used in patient-focused drug development, analyses what patients post publicly in forums and social networks. It gives access to very large volumes of unsolicited accounts in patients' own words at low cost, with a high chance of surfacing concepts that researchers had not anticipated \citep{cimiano2026sml}. It reaches only patients who post publicly and relies on self-report that cannot be checked. Country and demographic information depend on whatever metadata happen to be available. Because every post is already complete when it is collected, researchers cannot ask a follow-up question \citep{cimiano2026sml}.

A third strand of patient research, structured patient platforms and surveys, reaches scale by fixing the format. Online patient communities and patient-reported registries collect structured data from large numbers of patients; PatientsLikeMe, for example, describes itself as a quantitative personal research platform on which members share computable data about symptoms, treatments and health \citep{wicks2010plm}. Large patient surveys work in the same way. Structured formats make aggregation straightforward, but they capture only the items defined in advance and the narrative of how a patient's journey unfolded, why decisions were taken and how events connect remains largely outside them.

\subsection{AI interviewers have been studied in single episodes}

Before large language models, health chatbots were studied across a heterogeneous set of use cases, with mental health the most common target and chronic conditions such as asthma, hypertension and type~2 diabetes also represented \citep{laranjo2018}. A 2018 systematic review found that their dialogue was managed mostly by finite-state or frame-based logic and described the field as emerging, with few randomised evaluations \citep{laranjo2018}; a 2020 meta-analysis of mental-health chatbots judged the evidence for their effectiveness weak \citep{abdalrazaq2020}. Both reviews cover systems that predate large language models. Work on relational agents from that period showed the same in practice: in near-daily conversations over a month, users rated a computer agent that coached physical activity as a better working partner, and wanted to keep using it, when it made small talk, showed empathy and kept continuity between conversations than when these behaviours were removed \citep{bickmore2005tochi,bickmore2005pec}.

Large language models answer medical licensing-examination questions at passing level \citep{singhal2023medpalm} and retrieval-augmented generation grounds their output in curated corpora \citep{lewis2020rag}. One LLM-based system, AMIE, has been evaluated for history-taking in simulated diagnostic consultations \citep{tu2025amie} and another, PreA, was deployed to take pre-consultation histories from patients in a randomised trial \citep{tao2026prea}. Outside the consultation, a personal health agent built from three specialist sub-agents for data analysis, health knowledge and coaching answers an individual's health questions from their wearable and medical-record data; it was evaluated on eleven benchmark tasks by health experts and end users \citep{heydari2026pha}.

Conversational surveys predate large language models: in a field study with about 600 participants, a chatbot that asked open-ended questions and probed the answers drew more engaged and more informative responses than an online questionnaire \citep{xiao2020conversational}. Interviewers built on large language models have since been tested against a chatbot with fixed questions, and their responses scored well on established quality measures but rarely captured participants' specific motives or personal examples \citep{cuevas2025qualitative}. In economics, AI-led interviews have produced thematically richer answers than other survey methods for collecting qualitative data at scale and reached thematic saturation in samples as small as those of human-led studies \citep{chopra2023qualitative}. A simple open-source platform now runs such interviews, including by voice and its interviews have been compared with those of human experts \citep{geiecke2024conversations}.

People may also tell an automated interviewer things they would not tell a person. In surveys, respondents report sensitive behaviour more often when no interviewer is present, because they edit their answers to avoid embarrassment in front of one \citep{tourangeau2007sensitive}. People who believed that a virtual interviewer was run entirely by a computer disclosed more than people who believed a person was operating it \citep{lucas2014computer}. Soldiers back from deployment reported more symptoms of post-traumatic stress to a virtual interviewer than on their official health questionnaire, and even more than on an anonymous version of that questionnaire \citep{lucas2017reporting}. These studies involved specific groups and virtual interviewers built before large language models. Still, they suggest that an automated interviewer that does not judge can reach experiences that patients hesitate to share with another person.

Incentives also shape what people report. When participation is paid, some participants misrepresent who they are to qualify: in studies on a crowdsourcing platform, participants misrepresented characteristics such as demographics or product ownership to meet eligibility criteria and for rare populations a large share of respondents may be impostors \citep{chandler2017lie}.

The research interviewers and clinical systems described here share a design: they collect information from a respondent in a single episode. The clinical systems serve care and each is built around a single encounter: AMIE ends in a diagnostic assessment, evaluated with patient actors and PreA in a referral report for the consulting specialist \citep{tu2025amie,tao2026prea}. Additionally, of the two clinical systems, only PreA was tested with real patients, 2,069 in two health centres \citep{tao2026prea}. The personal health agent does work with longitudinal data, but is limited to wearable and medical-record data, not first-person patient accounts \citep{heydari2026pha}.

None of these systems collect research evidence from patients over time, across many diseases and countries, while making the conversation itself useful to them; that is the first gap the present methodology addresses. The second concerns interviewing logic. These designs sit near one of two extremes, either a scripted questionnaire or a largely free LLM conversation and neither fully suits multi-session data capture against a pre-defined scope.

\subsection{The platform adds an adaptive, longitudinal interview to the established approaches}

\begin{table}[htbp]
\centering
\footnotesize
\caption{Comparison of established approaches to patient research and the AI-moderated platform described in this paper. Sources for statements about the established approaches are cited in the column heads and cells; a cell without a citation follows from the definition of the approach.}
\label{tab:comparison}
\renewcommand{\arraystretch}{1.1}
\setlength{\tabcolsep}{3pt}
\begin{tabular}{L{2.0cm} L{3.0cm} L{3.0cm} L{3.0cm} >{\columncolor{blue!6}}L{4.0cm}}
\toprule
\textbf{Dimension} & \textbf{Recruited-panel interviews} \citep{fda2022pfdd2,ephmra} & \textbf{Social media listening} \citep{cimiano2026sml,humphrey2017comparison} & \textbf{Structured patient platforms and surveys} \citep{wicks2010plm,frost2008plm,fda2022pfdd2} & \textbf{AI-moderated platform (this paper)} \\
\midrule
Scale & Small samples; saturation in a homogeneous group typically within 9 to 17 interviews \citep{guest2006interviews,hennink2022saturation} & Very large volumes of posts \citep{cimiano2026sml} & Large communities or survey samples \citep{wicks2010plm} & More than sixty thousand registered patients and caregivers in more than twenty disease areas \\
\arrayrulecolor{black!20}\specialrule{0.3pt}{1.5pt}{1.5pt}\arrayrulecolor{black}
Geographic reach & Bounded by recruiter networks & Wherever patients post publicly; location only where metadata exist \citep{cimiano2026sml} & Wherever the platform or survey is offered & Wherever the application is available; more than ten languages \\
\arrayrulecolor{black!20}\specialrule{0.3pt}{1.5pt}{1.5pt}\arrayrulecolor{black}
Selection profile & Paid panellists recruited from agency databases \citep{ephmra} & Patients who post publicly \citep{cimiano2026sml} & Community members or survey panellists & Patients with smartphone access who engage with a digital companion \\
\arrayrulecolor{black!20}\specialrule{0.3pt}{1.5pt}{1.5pt}\arrayrulecolor{black}
Participant motivation & Honorarium per session \citep{ephmra} & Not solicited by a study & Peer support (communities) \citep{frost2008plm} or honorarium (surveys) \citep{ephmra} & Educational value; the companion improves with every detail shared \\
\arrayrulecolor{black!20}\specialrule{0.3pt}{1.5pt}{1.5pt}\arrayrulecolor{black}
Modalities of input & Spoken interview, recorded & Public posts & Structured forms; free text in forums & Typed text, voice messages, uploaded documents \\
\arrayrulecolor{black!20}\specialrule{0.3pt}{1.5pt}{1.5pt}\arrayrulecolor{black}
Temporal availability & Scheduled sessions with a moderator & Continuous, passive collection & Continuous for communities; fixed fieldwork for surveys & Continuous; patients interact at times of their choosing \\
\arrayrulecolor{black!20}\specialrule{0.3pt}{1.5pt}{1.5pt}\arrayrulecolor{black}
Follow-up questions & Yes, within the session \citep{fda2022pfdd2} & None; posts are complete when collected \citep{cimiano2026sml,humphrey2017comparison} & Only through predefined items \citep{fda2022pfdd2} & Yes, adaptively and across sessions \\
\arrayrulecolor{black!20}\specialrule{0.3pt}{1.5pt}{1.5pt}\arrayrulecolor{black}
Consistency checks & Moderator can probe during the interview \citep{fda2022pfdd2} & None; what a post states, including identity and diagnosis, cannot be checked \citep{fda2022pfdd2} & Range and logic checks on predefined fields & A contradictory duration or an incomplete answer triggers a follow-up question \\
\arrayrulecolor{black!20}\specialrule{0.3pt}{1.5pt}{1.5pt}\arrayrulecolor{black}
Unanticipated topics & Can emerge in conversation & Likely to surface \citep{cimiano2026sml,humphrey2017comparison} & Captured only outside the predefined items, e.g.\ in forums & Patients can raise anything; volunteered facts are captured \\
\arrayrulecolor{black!20}\specialrule{0.3pt}{1.5pt}{1.5pt}\arrayrulecolor{black}
Data depth per participant & High within a single session \citep{humphrey2017comparison} & Limited: fragments the patient chose to post \citep{humphrey2017comparison} & Bounded by the predefined items \citep{fda2022pfdd2} & High: the full story in the patient's own words, with documents, built up over repeated conversations \\
\arrayrulecolor{black!20}\specialrule{0.3pt}{1.5pt}{1.5pt}\arrayrulecolor{black}
Longitudinal continuity & Repeat interviews only where the protocol schedules them & Snapshots of what patients chose to post & Repeated structured updates possible \citep{frost2008plm} & Full patient journey: retrospective, anamnesis-like history, then prospective follow-up \\
\arrayrulecolor{black!20}\specialrule{0.3pt}{1.5pt}{1.5pt}\arrayrulecolor{black}
Cross-country comparison & Requires recruitment in each country & Limited by available location metadata & Possible where the same instrument is used in each country & Same topics in every country; countries and subgroups can be compared in one dataset \\
\arrayrulecolor{black!20}\specialrule{0.3pt}{1.5pt}{1.5pt}\arrayrulecolor{black}
Cost per additional participant & High: recruitment, honorarium and moderator per interview \citep{humphrey2017comparison,ephmra} & Low; uses existing posts \citep{humphrey2017comparison} & Depends on recruitment and administration & Low: no human moderator and no honorarium per interview \\
\bottomrule
\end{tabular}
\end{table}

The methodology builds on the conversational capability of large language models, shown for open-ended diagnostic dialogue \citep{tu2025amie}, relational agents research \citep{bickmore2005tochi,bickmore2005pec}, retrieval-augmented generation \citep{lewis2020rag} and on the methodological and ethical standards of patient-reported outcomes research, real-world evidence and patient research \citep{fda2009pro,berger2017rwe,ephmra,mrscode}.

Table~\ref{tab:comparison} summarises the structural differences between the established approaches and the AI-moderated platform described here. The AI-moderated platform records the patient's story in their own words, including what the patient raises unprompted. It follows the full patient journey, from a retrospective history taken in the manner of an anamnesis to prospective follow-up as new events occur. Its incentive rewards completeness and accuracy, because every detail the patient shares improves their companion. Because it is a conversation, it can check answers as they come: a stated duration that contradicts the dates already known triggers a clarifying question and an incomplete answer a follow-up question. The platform adds to the established approaches and does not replace them.

\FloatBarrier
\section{Design Principles}
\label{sec:principles}

The approaches reviewed above leave a gap: none combines a reason to take part that does not depend on payment with an open interview on a defined set of topics and follow-up of the same patient over time. A platform that combines them holds the health data of many patients, so their protection has to be part of its design. The methodology therefore rests on four principles.

\emph{Value in return for participation.} If patient research is to scale globally and longitudinally, the patient must receive recurring value from every interaction, as highlighted by many patient-facing digital tools that routinely lose users before data collection is complete \citep{eysenbach2005}. On our platform, research data are a structured by-product of an interaction that is useful to the patient in itself: each fact the patient shares makes their AI companion better able to answer their questions from a curated, clinician-reviewed corpus. Participation is therefore motivated by informational value, without an honorarium, and because the companion improves with every accurate detail, the patient has a reason to report fully and truthfully.

\emph{A guided open interview.} The interview must feel natural to the patient and must cover a pre-specified set of clinical and experiential topics. The agent therefore maintains an explicit, dynamic model of what it still needs to learn, kept outside the language model in deterministic program code. We call this mechanism the Focus Graph.

\emph{Follow-up over time.} The interview continues beyond the first conversation, moving from retrospective to prospective interviewing. First, a \emph{personalisation} phase captures the patient's history using pre-defined, disease-specific topics. Then, a \emph{companion} phase tracks the journey forward as treatment changes, flares, healthcare encounters and clinically relevant life events occur.

\emph{Privacy by design.} The platform processes the health data of patients in several jurisdictions and health data are special-category data within the meaning of Article~9 of the EU General Data Protection Regulation (GDPR) \citep{gdpr2016}. Their protection is therefore a core property of the data pipeline architecture: patient data are used for research only after de-identification and results are shared with partners and in publications only as anonymised aggregates.

\section{Methodology}
\label{sec:method}

For the patient, these principles take the form of an AI health companion in a mobile application. The companion conducts the interview in two phases and the Focus Graph steers it turn by turn.
\subsection{Patients join without a recruiter and contribute text, voice messages and documents}
\label{sec:overview}

Patients find the application through online advertising, search and direct visits, referrals from patient associations and communities and awareness campaigns run with partners. Users must be at least sixteen years old to sign up. At sign-up the account holder selects the condition and consents to the terms of use and to the processing of health-related personal data as set out in the published privacy notice \citep{mhprivacy2026}. They then answer a short set of questions: whether they answer for themselves or as a caregiver, their current symptoms and biggest challenges, whether the condition has been diagnosed and when, year of birth, gender, country of residence and current treatments; some sign-up flows also ask for a postal code. We refer to these as the \emph{sign-up answers}. The patient then enters the interview configured for their disease.

Patients answer in typed text in their own language. They can also answer by voice message, which automatic speech recognition converts to text, and they can upload medical documents such as physician letters or discharge reports, which optical character recognition converts to text and a language model summarises. All three kinds of input enter the same downstream pipeline as text. The application translates each patient message into English when it is received and stores both versions; only the English text is used for research, so that every account is processed in one language. Patients may skip any question.

Because the interviewer is an AI agent, interviews take place on demand and many run at the same time, and an additional interview requires neither a human moderator nor an honorarium. This makes continuous operation across many disease areas and countries economically feasible. The agent architecture and the data pipeline are disease-agnostic, but the platform is launched disease by disease: each disease area is added by curating a \emph{configuration}, which holds the content of its interview, the educational corpus and the extraction vocabulary. At the time of writing the platform has active configurations in more than twenty disease areas, spanning dermatological, rheumatological, gastrointestinal, neurological, respiratory, cardiovascular, endocrine, renal and hepatic conditions, oncology, gynaecology, sleep disorders and rare diseases. The application is available in more than ten languages, including English, German, French, Italian, Spanish, Portuguese, Dutch, Polish, Slovak, Greek and Japanese. By the end of October 2026, more than sixty thousand patients and caregivers had registered on the platform.

\subsection{The companion answers patients' questions and keeps an overview of their condition}
\label{sec:companion}

What patients receive in return is an AI health companion. Its answers are based on medically validated sources and on the experience of other users of the platform and include their sources \citep{mhprivacy2026}. Any information shared by the patient makes these answers more tailored to them. Once the first conversation is complete, a personal overview of the patient's condition becomes available in the application, together with a report that the patient can download. Both are generated from what the patient has provided, and the report can be updated with every new entry in the conversation and downloaded again \citep{mhprivacy2026}. When they report a new event or correct something said earlier, the companion asks what happened, when and why, and how the patient has felt since, and the overview and report are updated. Questions left unanswered in the personalisation phase are taken up when the conversation allows. The same patient's journey is thus observed before and after each new event without re-recruitment. The companion is an educational tool: it is designed not to give individualised clinical advice, diagnostic statements or treatment recommendations.

\subsection{The Focus Graph}
\label{sec:focuschain}
\label{sec:focusgraph}

The Focus Graph is the mechanism that maintains, updates and acts on an explicit representation of what the agent still needs to learn from a given patient; this representation is kept outside the language model, is changed only through deterministic logic and allows topic coverage to be computed. The Focus Graph avoids the weaknesses of the two design extremes for LLM-based interviewing. A fixed script asks the same questions in the same order whatever the patient has already said, which forces patients to repeat themselves. A free conversation has no explicit representation of what is to be learned, so its coverage varies and is difficult to audit.

\subsubsection{The language model converses and program code keeps the interview state}

The design separates conversation generation from interview-state management. The language model conducts the conversation: it interprets the patient's latest response and phrases one natural follow-up question at a time in the patient's language. Deterministic program code, the runtime, maintains the interview state, determines which topics apply to the patient, validates extracted answers before they are recorded and determines when the interview ends. The language model never writes directly to the interview state and never decides on its own that an interview is finished.

\subsubsection{Topics hold the sub-fields that a patient answers}

For each disease area the Focus Graph defines \emph{topics}: the clinical and experiential subjects that constitute the target evidence base. Topics typically cover the diagnostic journey (symptom onset, first contact with a physician, time to diagnosis, the physicians consulted and what delayed the diagnosis), current and prior treatments with the reasons for switching and the burden of disease with its impact on daily life and work. Each topic holds one or more \emph{sub-fields}, the smallest units a patient can answer: a choice from fixed options, free text, a number, a date or a duration (Figure~\ref{fig:focusgraph}a). A topic on the first contact with the health system may, for example, hold three sub-fields: the time from the first symptoms to the first visit, the type of physician seen first and the outcome of that visit. A topic is finished only when each of its sub-fields is settled. Topics are then grouped into topic sets: a \emph{base} set that applies to every patient of the disease area and \emph{variant} sets that are selected by an answer given at sign-up, for example whether the condition has been diagnosed, is suspected or has not been diagnosed.

One patient response can settle several sub-fields, in one topic or in several, including facts volunteered outside the immediate subject of the question. Conversely, a topic with several sub-fields may need more than one follow-up when the patient answers only part of it. The graph is not traversed as a fixed sequence: the state of every sub-field is recomputed after every patient response, so information can arrive in any order.

\subsubsection{Dates and durations are held as ranges}

The graph also holds the dates of journey events, such as symptom onset, first healthcare contact, diagnosis or the start of a therapy and the durations between pairs of them, such as onset to first visit or first visit to diagnosis. Timing enters the graph as the answer to a sub-field that asks for a duration and as a date given at sign-up, for example the month and year of diagnosis. For every timing statement the language model also returns a range in months and the runtime holds all ranges in one simple temporal network over these events \citep{dechter1991temporal}, from which it derives the earliest and latest plausible time of each event and the bounds of each duration.

\subsubsection{Gates decide which sub-fields apply to a patient}

A \emph{gate} makes a topic, or a single sub-field, depend on an answer recorded elsewhere in the graph: it names a source sub-field and the value that opens it. After every turn the runtime evaluates each gate to one of three verdicts. A gate is open when the recorded answer of its source is the required one to make the target of the gate answerable. It is shut when the recorded answer is another option, meaning that the target of the gate does not apply to this patient. It is pending when the source has not yet been settled, or was answered without a codable option, so the target cannot be asked yet but may still become reachable.

\begin{figure}[tbp]
\centering
\includegraphics[width=\textwidth]{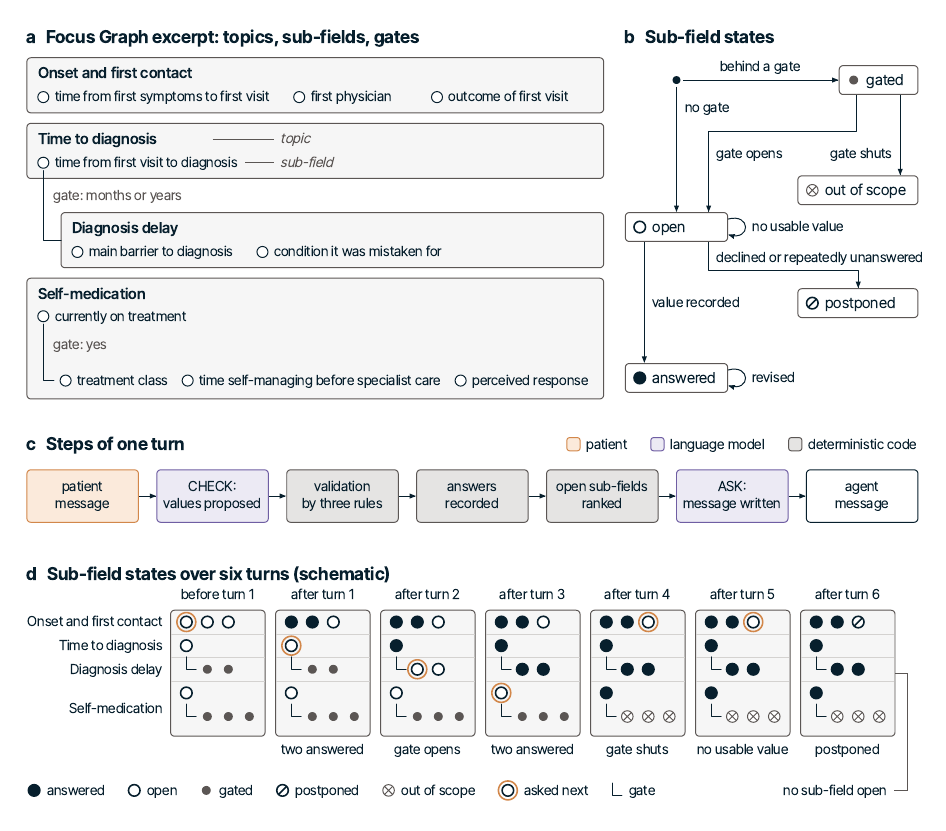}
\caption{\textbf{The Focus Graph: structure, sub-field states, turn cycle and state over an interview.} (\textbf{a})~Topics, sub-fields and gates in an excerpt of the configuration for chronic urticaria. A gate links a source sub-field to a target topic or to target sub-fields and names the source field answers that open it. (\textbf{b})~States of a sub-field and the transitions between them. A sub-field starts in the top left corner. (\textbf{c})~Steps of one turn. CHECK and ASK are language-model calls; validation, recording and ranking are deterministic code. (\textbf{d})~States of the sub-fields before and after each turn of a schematic interview: a reply that settles two sub-fields, a gate that opens, a gate that shuts and a sub-field that is postponed after repeated questions without a usable answer. The ASK call may choose any open sub-field, so the questions shown follow one of several possible orders; the replies are illustrative.}
\label{fig:focusgraph}
\end{figure}

Each \emph{sub-field} is always in exactly one state (Figure~\ref{fig:focusgraph}b). It is \state{answered} when a usable value has been recorded. It is \state{open} when it is reachable and not yet settled, the only state in which it may be put to the patient. It is \state{gated} when its gate is pending. It is \state{out of scope} when its gate is shut, so that it does not apply to the patient. It is \state{postponed} when it was settled without data, because the patient declined it or it was asked repeatedly without a usable answer. An answered sub-field can be revised by a later answer. A postponed sub-field is not raised again in the personalisation phase and is taken up in the companion phase. The number of possible questions therefore changes throughout the interview: opening a gate adds targets and a shut gate removes its targets both from the patient's interview and from the coverage calculation.

In the configuration for chronic urticaria (Figure~\ref{fig:focusgraph}a), for instance, the topic on what delayed the diagnosis opens only when the patient reports that months or years passed between the first visit and the diagnosis and is shut when the diagnosis followed within days. In the topic \emph{Self-medication}, a report of current treatment opens three sub-fields: the class of the treatment, the time of self-management before specialist care and the perceived response. The interviewer therefore asks for these details only when the patient reports a current treatment.

\subsubsection{Each patient turn runs through two model calls with deterministic validation between them}
\label{sec:turncycle}

During the personalisation phase, each patient turn passes through two language-model calls separated by deterministic validation (Figure~\ref{fig:focusgraph}c).

In the first call, CHECK, the patient's response is processed by a language model that is constrained to return a structured function call. For each sub-field to which the response gives an answer, the call returns the patient's own words as a short quotation, the option the patient chose if the sub-field has a fixed number of options and whether the patient states that they cannot recall. For a statement about timing it also returns a range in months (``between one and two years'' becomes a range of 12 to 24~months). The call is instructed to mark a sub-field as answered only when it can quote the patient's words for it.

Code then checks each proposed answer against three rules before it is recorded. Firstly, an answer is recorded only if its sub-field has no gate targeting it or if the gate is an open one. A gate opened by another answer in the same reply counts as open. The rule does not require the sub-field to be unanswered, so a later answer by the patient can change any of the previously recorded values. Secondly, if one reply yields two different answers to the same single-choice sub-field, neither is recorded. And thirdly, a stated duration that does not fit the dates already known is not recorded - the patient is asked about it once and whatever they then say is accepted. Every accepted answer is added to the interview's record and the state of each gate and sub-field is worked out again.

Code then decides what the agent may do in this turn. Normally it may ask about one of the sub-fields that are \state{open} or answer a question the patient has asked and it may pause the interview if the patient has asked to stop. When no sub-field is \state{open}, or the end of the interview is reached, the only option left is to hand the conversation over to the companion phase. Code also ranks the \state{open} sub-fields: those that date the main events of the journey come first, followed by those whose answer opens or shuts a gate.

In the second call, ASK, a language model receives the interview state, the ranked sub-fields and the retrieved educational passages and writes the message to the patient. In a single function call it also declares what it is doing and which sub-field it asks about and code refuses any declaration outside the options it allowed for that turn. A question therefore always concerns one \state{open} sub-field, so the agent cannot return to one that is \state{answered} or \state{postponed}, and it cannot end the interview while a sub-field is still \state{open}. The agent can also reply to the patient without asking anything. All messages are written in the patient's language.

\subsubsection{A question can come with an acknowledgement and a short educational passage}
\label{sec:nudging}

A separate interviewer policy governs how the question is put to the patient. Under this policy the ASK call composes a message from up to three elements: a brief acknowledgement of the patient's previous answer, a short piece of educational information relevant to the upcoming topic, retrieved from a curated indication-specific corpus by retrieval-augmented generation \citep{lewis2020rag} and phrased conversationally in the patient's language and the single follow-up question that follows from the Focus Graph state. The acknowledgement and the educational passage are used where they fit the conversation and are calibrated so that the turn is neither cold nor overloaded with empathy or information. We refer to the pairing of a question with an educational passage as educational nudging.

The educational corpus is curated per disease area from peer-reviewed scientific literature indexed in PubMed and is reviewed by clinicians before deployment. Retrieval is performed against the topic of the planned question. Content delivered to the patient remains at the level of general indication knowledge as the platform is designed not to issue individualised clinical advice, diagnostic statements or treatment recommendations. The same corpus, together with aggregated experience shared by other users, supports the companion's question-answering function, whose answers cite their sources.

\subsubsection{The personalisation phase ends when no sub-field is open, a limit is reached or the patient stops}
\label{sec:completion}

As patients respond and share information in the conversation, the Focus Graph is always changing: sub-fields become answered and their values are updated, gates flip open and shut, sub-fields get postponed (Figure~\ref{fig:focusgraph}d). The personalisation phase ends when nothing is left to ask, that is, when no sub-field is in the \state{open} state, as in the last frame of the example. The runtime also hands the conversation over to the companion phase when the patient asks to stop or signals that the questions are a burden, when a maximum number of questions is reached or when too few sub-fields were answered over the most recent questions, so the length of the interview is dynamically bounded. The patient can pause at any time and return later. Coverage, the share of the applicable required sub-fields and high-priority dates that were answered, is reported but is not used to decide when to stop. Gated and postponed sub-fields remain in its denominator, so coverage measures what was not obtained as well as what was; only sub-fields that are \state{out of scope} are excluded, because they do not apply to the patient.

\subsection{Worked example on the configuration for chronic urticaria}
\label{sec:example}

The patient, the utterances and the agent turns of this vignette are invented and do not correspond to any real patient. The topics, sub-fields, options and the gate follow the platform's configuration for chronic urticaria, with identifiers written out in plain words. Chronic urticaria is used solely because its diagnostic journey (recurrent wheals that are often first attributed to allergy) illustrates the mechanics well; the mechanism itself is disease-agnostic.

\begin{figure}[tbp]
\centering
\includegraphics[width=\textwidth]{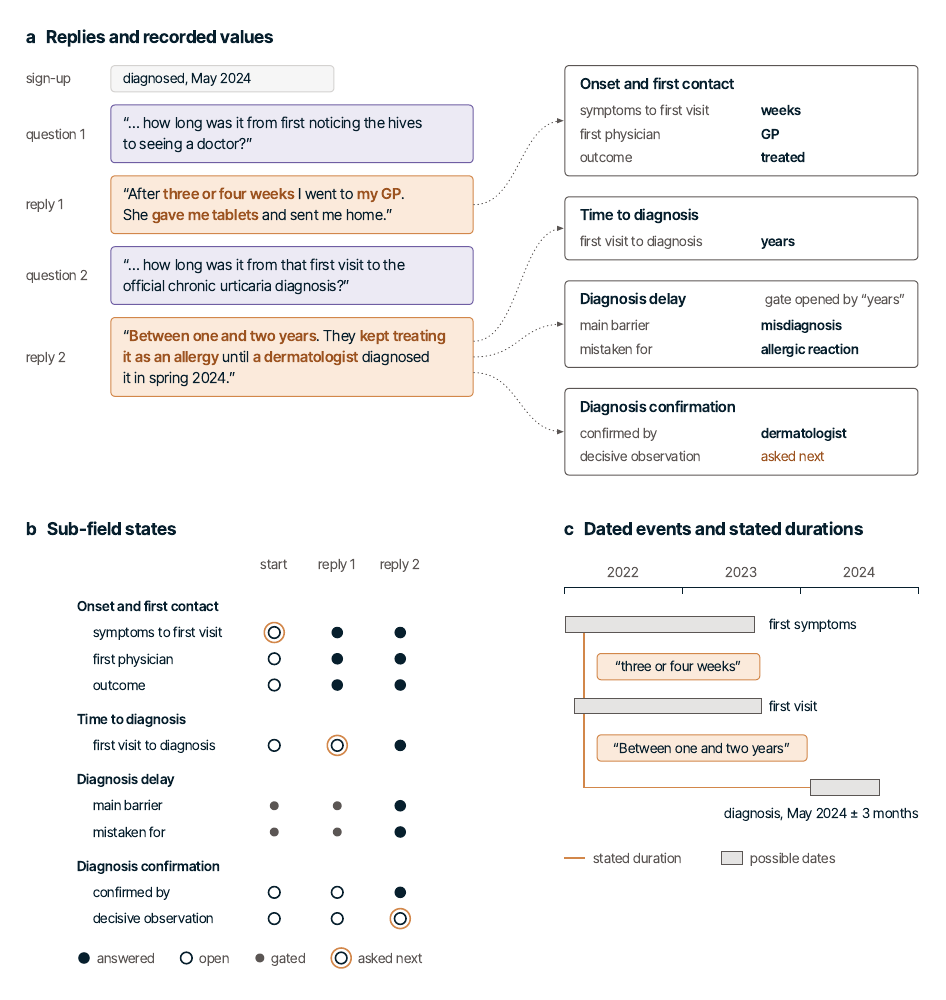}
\caption{\textbf{Worked example on the configuration for chronic urticaria.} A fictional exchange; the agent's questions are shortened. (\textbf{a})~The patient's replies and the values recorded from them, by topic. Words in bold are the quotations returned with each value. The answer ``years'' opens the gate of the topic \emph{Diagnosis delay}, whose sub-fields are filled from the same reply. (\textbf{b})~States of the sub-fields at the start and after each reply, with the symbols of Figure~\ref{fig:focusgraph}. (\textbf{c})~Dated events and the stated durations that link them. A bar covers the dates that remain possible for an event: the diagnosis from the sign-up answer, held with a tolerance of three months, the first visit 12 to 24~months before it and the first symptoms three to four weeks before the first visit.}
\label{fig:example}
\end{figure}

At sign-up the patient stated that the condition has been diagnosed and gave May~2024 as the date of diagnosis (Figure~\ref{fig:example}). This answer narrows down the topics to those meant for diagnosed patients and the date is kept as the date of the diagnosis, with a tolerance of three months on either side, against which later statements about timing are checked. Four topics are followed here, the first two from the base set and the last two from the set for diagnosed patients. \emph{Onset and first contact} has three sub-fields, all \state{open}: the time from the first symptoms to the first visit (days, weeks, months, years or not yet seen), the type of physician seen first and the outcome of that visit (Figure~\ref{fig:example}a). \emph{Time to diagnosis} has one sub-field, which is \state{open}: the time from the first visit to the diagnosis (days, months or years). \emph{Diagnosis delay} has two sub-fields: the main barrier to diagnosis and, optionally, the condition for which the symptoms were mistaken. Both are \state{gated} and their gate opens when the time from the first visit to the diagnosis is months or years. \emph{Diagnosis confirmation} has two sub-fields, both \state{open}: the type of physician who confirmed the diagnosis and the decisive observation.

The exchange is given in English translation. The ASK call opens the topic \emph{Onset and first contact} with the agent's first question: ``Thank you for telling me about your hives. Roughly how long was it from first noticing the hives to seeing a doctor?'' The patient replies: ``After three or four weeks I went to my GP. She gave me tablets and sent me home.''

From this reply the CHECK call proposes three answers, each with the patient's words: the time from the first symptoms to the first visit is \emph{weeks} (``three or four weeks''), the physician seen first is a general practitioner (``my GP'') and the outcome of the visit is \emph{treated} (``gave me tablets''). Only the first was asked; the other two were volunteered. None of the three sub-fields has a gate and no proposal conflicts with another, so the runtime records all three (Figure~\ref{fig:example}a) and the topic is finished with one reply. Nothing in the reply concerns the diagnosis, so the gate of \emph{Diagnosis delay} stays pending and its two sub-fields stay \state{gated} (Figure~\ref{fig:example}b). The ranked list of \state{open} sub-fields is headed by the time from the first visit to the diagnosis, which dates the first visit relative to the diagnosis.

For the agent's second question the ASK call takes the sub-field at the head of that list and composes an acknowledgement, an educational passage and the question: ``Thank you. In chronic urticaria the wheals come and go for six weeks or longer. Roughly how long was it from that first visit to the official chronic urticaria diagnosis?'' The patient replies: ``Between one and two years. They kept treating it as an allergy until a dermatologist diagnosed it in spring 2024.''

From the second reply the CHECK call proposes four answers. The time from the first visit to the diagnosis is \emph{years} (``Between one and two years''), returned here with the range of 12 to 24~months that the patient stated. The main barrier to diagnosis is \emph{misdiagnosis} (``kept treating it as an allergy'') and the condition for which the symptoms were mistaken is an allergic reaction (``an allergy''). The diagnosis was confirmed by a dermatologist (``a dermatologist''). The runtime validates the four answers together. The answer \emph{years} opens the gate of \emph{Diagnosis delay}, so the two answers that belong to that topic are recorded in the same step; had the patient said that the diagnosis followed within days, the gate would have shut and the two values would not have been recorded. The stated duration is checked against the dated events already held: none contradicts it, so it is recorded. With the tolerance on the sign-up date, the timeline now places the diagnosis between February and August~2024, the first visit between February~2022 and August~2023 and the first symptoms three to four weeks before the first visit (Figure~\ref{fig:example}c). The season that the patient mentions answers no sub-field; it is not recorded in the interview and is extracted later from the de-identified text. One sub-field of the four topics remains \state{open}, the decisive observation, and in this vignette the ASK call asks about it next: ``That sounds like a long road. When the dermatologist made the diagnosis, what settled it?''

\section{All analysis runs on de-identified data}
\label{sec:pipeline}

The conversations contain direct identifiers (names, contact details, dates of birth), indirect identifiers (unique personal narratives, places of residence, employers and rare demographic combinations, which matter especially in rare diseases) and special-category health data. Before any analysis, the data recorded by the application are therefore copied from an \emph{identified data zone}, a database that only the automated processing pipeline may read, into a \emph{de-identified data zone}, on which all analysis takes place and which can also be queried by data analysts. Data flows in this direction only and only the columns needed for analysis are carried over. The description follows the operating company's data anonymisation policy in its version of 13~October 2026.

Three terms are used in distinct senses, following that policy and the GDPR. \emph{De-identification} is the removal or replacement of identifying details in text and records and is the umbrella term for the processing steps described in this section. \emph{Pseudonymisation} (Article~4(5) GDPR) is the transformation of personal data so that they can no longer be attributed to a person without additional information that is kept separately \citep{gdpr2016,edpb2025pseudo}. \emph{Anonymisation}, on the other hand, is processing after which a person is no longer identifiable by means reasonably likely to be used, so that the data fall outside the scope of the Regulation (Recital~26) \citep{cjeu2016breyer,cjeu_srb}. The de-identified zone holds pseudonymised personal data and only aggregated outputs leave it.

\subsection{Different processing policies apply per column}
\label{sec:register}

\begin{figure}[tbp]
\centering
\includegraphics[width=\textwidth]{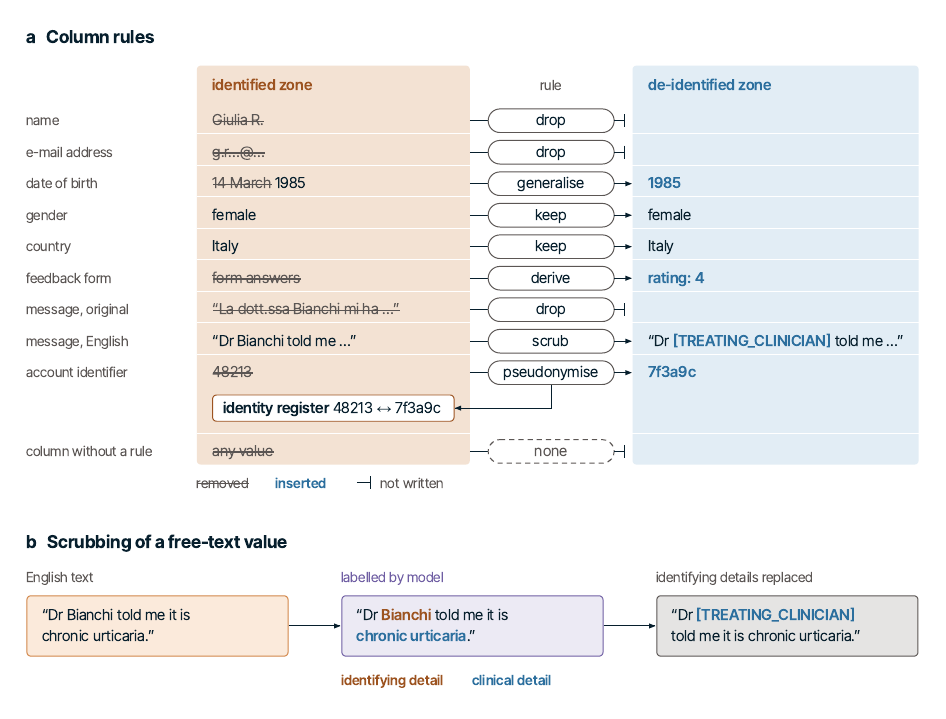}
\caption{\textbf{De-identification: column rules and free-text scrubbing.} Data of one fictional patient. (\textbf{a})~The rule that the de-identification job applies to each column, with the value in the identified zone and the value written to the de-identified zone. The original-language text of a message is dropped and its English translation is scrubbed. An identifier is replaced by a random pseudonym and the link between the two is held in the identity register in the identified zone. A column without a rule is not written. (\textbf{b})~Scrubbing of one free-text value: the English text; the reply of the language model, in which identifying and clinical details are labelled; and the text after code has replaced each identifying detail by the name of its category.}
\label{fig:dataflow}
\end{figure}

De-identification is performed by a single job that processes each table in turn. A rule table kept in code assigns each listed column one of six rules (Figure~\ref{fig:dataflow}a). A column under the \emph{drop} rule is not written to the de-identified zone; this applies, among others, to names, e-mail addresses, login tokens, the original-language text of messages, the text of uploaded documents and free-text feedback. A column under \emph{keep} is written unchanged, for example gender and country of residence. Under \emph{generalise} a value is made less granular: where a full date of birth is stored, only the year is preserved. Under \emph{derive} only a value computed from the column is written, for example a numeric rating computed from a feedback form. Under \emph{scrub} free text is written only after its identifying details have been replaced by masking tokens, which applies to chat messages, free-text sign-up answers, occupation and the summaries of uploaded documents. Under \emph{pseudonymise} an identifier is replaced by a random pseudonym and the link between the two is kept in an \emph{identity register} in the identified zone. A column that has no processing rule is not written to the de-identified data zone.

The dates of clinical events are stated by patients in free text and are retained there, because the timing of diagnosis and treatment is the subject of the analysis. Where a postal code was given, an administrative region is derived from it for regional analysis. Changes to the rule table are made through code review and are versioned.

\subsection{Free text is scrubbed of identifying details and keeps its clinical content}
\label{sec:scrub}

The automatic de-identification of clinical free text using named entity recognition (NER) is an established task \citep{stubbs2015deid}. Here it is applied to what patients write themselves. Every value under the scrub rule is processed before it is written to the de-identified zone (Figure~\ref{fig:dataflow}b). A large language model receives the English translation and returns it with each identifying detail and each clinical detail labelled by category. For a chat message the preceding messages of the same conversation are supplied as context and for a sign-up answer the question. Deterministic logic then validates the model's reply against a fixed format and a value whose reply fails validation is retried. Each identifying detail is then replaced by the name of its category in square brackets, for example \texttt{[PERSON]}, while clinical details remain as text. Only the resulting text is written to the de-identified zone.

Scrubbing replaces the names of patients, relatives and other private persons and those of individual treating clinicians. It also replaces contact details, addresses and places of residence, employers and other organisations connected to the person, identifying numbers such as insurance and record numbers, web addresses, full dates of birth and statements of nationality, religion or political affiliation. Scrubbing retains clinical content: diseases, symptoms, drugs, dosages, procedures, tests, test results and body parts. It also retains care sites and medical specialties, the dates and durations of clinical events, stated age and country of residence. An identifying detail that sits within a retained one is still replaced: a practice named after its physician is written as ``Praxis Dr.~\texttt{[TREATING\_CLINICIAN]}''. The model and its instructions are versioned. 

\subsection{Identifiers are replaced by random pseudonyms and the register that links them stays in the identified zone}
\label{sec:zones}

Each account, conversation and message identifier is replaced on first processing by a pseudonym that is generated at random and is not derived from the original identifier. A pseudonym, once issued, is never reassigned. The link between an original identifier and its pseudonym is held solely in the identity register, in the identified zone.

The identified zone holds the source copy, the identity register and the detection results of the scrubbing step and is read and written by the processing pipeline only. The de-identified zone holds the de-identified tables, the event log and the aggregated outputs and the database roles that read it have no access to the identified zone. Identified operational views for patient support are kept outside the de-identified zone. Where an account is removed from the scope of processing, its records in the de-identified zone and its detection results are deleted in a single operation and its pseudonyms are retired permanently. Retention criteria for personal data are those of the published privacy notice \citep{mhprivacy2026}.

\section{De-identified narratives are converted into a versioned event log}
\label{sec:eventlog}
\label{sec:structuring}

The Focus Graph system described above exists to steer the flow of one conversation: it determines what a patient may be asked next and operates on the identified conversation inside the application. Research data, however, are produced by a separate process on de-identified data. Here, the patient's messages, sign-up answers and summaries of documents they uploaded, including facts volunteered outside the interview and companion-phase messages, are read together and the clinically relevant facts extracted from them form an append-only \emph{event log}. Patient-journey analysis is based on the event log, as it structures every patient's account with the same versioned vocabulary, independently of how the interview configuration has changed over time. A preprint describes in detail the domain model on which the event log is based and its mapping to object-centric event logs for process mining \citep{bala2026ocel}. This section describes the event log as it is implemented.

\begin{figure}[tbp]
\centering
\includegraphics[width=\textwidth]{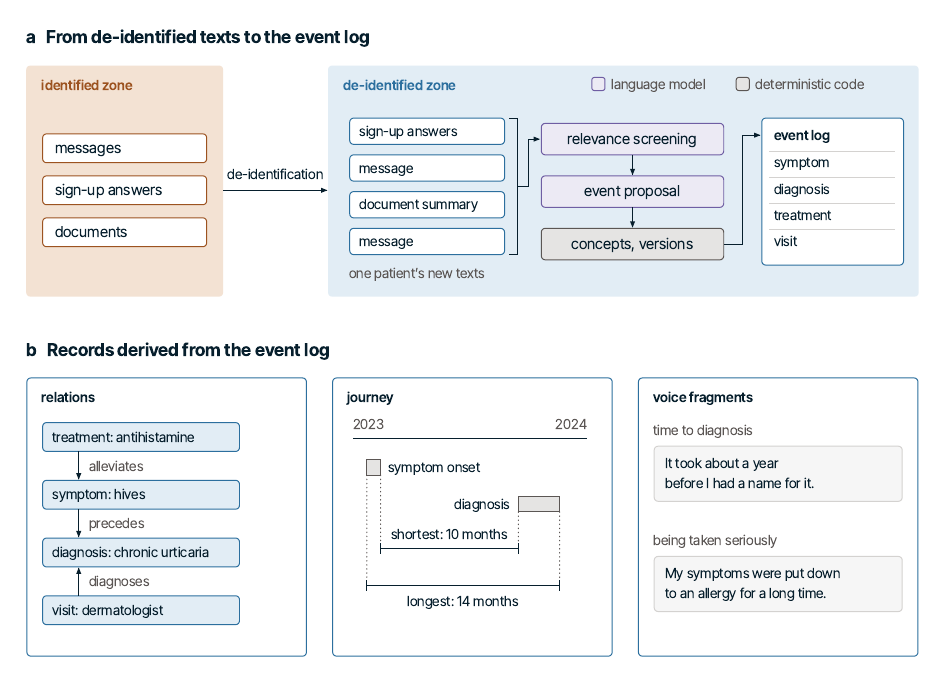}
\caption{\textbf{From de-identified text to the event log and the records derived from it.} (\textbf{a})~After each de-identification run, all texts of a patient that have not yet been processed (messages, sign-up answers and summaries of uploaded documents) are read together, in the order in which they were written. Relevance screening and event proposal are language-model steps. The assignment of concepts and the writing of versions are deterministic code. (\textbf{b})~Records derived from the event log of one patient: relations between events, as the patient reported them; the journey, here two milestones whose dates are ranges (symptom onset in April 2023 and diagnosis between March and May 2024), so that the duration between them is a range from the shortest to the longest possible span; and voice fragments, each with a topic and a statement reworded by a language model. The patient, the topics and the statements are fictional; this patient is not the patient of Figure~\ref{fig:example}.}
\label{fig:pipeline}
\end{figure}

The process that identifies the clinically relevant and typed facts, or \emph{events}, from a patient's conversation is called \emph{event extraction}. In this extraction a deterministic check first sets aside text with too little patient input and \emph{relevance screening} then sets aside text that is not genuine patient content (Figure~\ref{fig:pipeline}a). In \emph{event proposal} a language model then finds and proposes events and in \emph{concept assignment and versioning} deterministic code normalises verbatim mentions of clinical concepts (for example, treatment names or symptoms) to standardised \emph{concept codes} and writes each change to an existing event as a new version.

Three kinds of artefacts are then derived from the events of each patient (Figure~\ref{fig:pipeline}b): \emph{relations} between events that the patient reported; the \emph{patient journey} per condition, with its \emph{milestones}, such as symptom onset and diagnosis and the durations between them; and \emph{voice fragments}, patient statements that carry sentiment about a specific clinically relevant topic, but that are not themselves clinical facts. `Voice' here means the voice of the patient and is unrelated to voice messages. The derived records are then aggregated over cohorts.

\subsection{A versioned vocabulary controls extraction}
\label{sec:vocabulary}

Extraction is controlled by pre-specified vocabulary packs. They define basic sets of rubrics like the event types with their fields and allowed values, the voice topics and the journey milestones, types of links between events and milestones. However, they also encode rules, such as allowed sources and targets of links in the event and milestone graphs. The packs also hold the vocabularies for normalisation of concepts from verbatim free text, such as conditions, symptoms, treatments etc. The vocabulary is authored under version control and published as an immutable \emph{release}. Each processing run is pinned to one release together with the prompt version and the model used for every language-model call and every event or derived artefact entry can thus be traced back to the full set of parameters used for their extraction and processing. Each event type has been inspired by and corresponds to a domain of the Observational Medical Outcomes Partnership (OMOP) Common Data Model \citep{overhage2012omop}.

\subsection{An event keeps the patient's exact wording and time information}
\label{sec:event}

An event is one patient-reported fact of one of nine pre-specified types. Five are continuous episodes that start and may end: treatment, symptom, hospitalisation, adverse event and disease status. Four are treated as discrete points in time: diagnosis, diagnostic procedure, healthcare visit and information search. An event carries information about the patient's medical journey as a whole and conditions are linked to it separately, so that one event can concern no condition, one condition or several. Co- and multimorbidity are thus encoded at the event scoping level.

The \emph{status} of an event states whether the fact occurred, is negated (the patient states that it did not happen, for example that they were never hospitalised) or is intended (planned but has not yet happened). A negated event records an explicit, known absence. A fact that the patient never mentioned, on the other hand, gets no event \citep{bala2026ocel}. Each event is placed on two timelines that are recorded separately: when the fact happened and when the patient first told it. The clinical start and, for continuous episodes, the clinical end are each a date range with a stated precision, so ``spring 2024'' is stored as a range and an episode also records whether it is ongoing or has stopped. A fact is first told at the time of its source, for example of the message.

\begin{figure}[tbp]
\centering
\includegraphics[width=\textwidth]{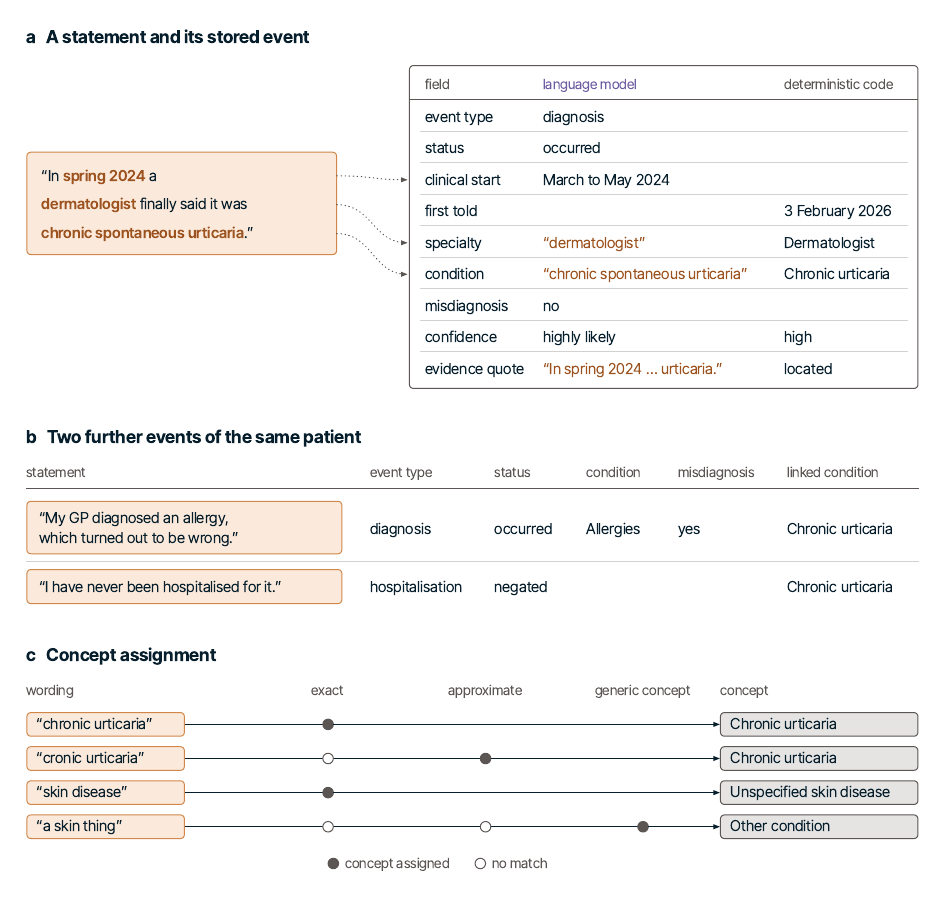}
\caption{\textbf{The stored event and concept assignment.} Field names are written in plain words. (\textbf{a})~A patient statement and the event stored for it. The middle column holds what the language model returns, including the patient's wording in quotation marks; the right column holds what deterministic code sets: the time at which the fact was first told, the concepts assigned to the wordings, the confidence band and the result of locating the quote in the de-identified text. (\textbf{b})~Events stored for two further statements: a diagnosis that proved wrong, which remains a diagnosis event and a negated hospitalisation. Both stay linked to the condition they concern. (\textbf{c})~Concept assignment for four wordings: by an exact match, by an approximate match or, when nothing matches or two concepts match equally, to the generic concept. Statements are fictional and belong to the patient of Figure~\ref{fig:pipeline}b.}
\label{fig:event}
\end{figure}

Beside these fields, which are common to all types, an event has a \emph{payload} with the fields of its type; Figure~\ref{fig:event}a shows a patient statement and the event stored for it. The payload of a diagnosis, for example, holds the condition that was diagnosed, who established the diagnosis and how certain it was, the diagnosing specialty and whether it was a misdiagnosis. A wrong diagnosis remains a diagnosis event: its payload names what was diagnosed and marks it as a misdiagnosis, while the event stays linked to the condition that was actually causing the symptoms (Figure~\ref{fig:event}b).

Every field that requires normalisation to a shared dictionary starts as the patient's exact wording, as it stands in the de-identified English text. The language model returns the wording and a standard name for it. The concept is assigned by deterministic code, which looks both up in the vocabulary. When nothing matches or two concepts match equally, it assigns the generic concept of that kind, for example ``other condition'' (Figure~\ref{fig:event}c).

Each event from a message or a sign-up answer records whether the patient or a caregiver wrote it. The extraction model rates its confidence in one of the ten verbal probability classes of \citet{yoon2025confidence}, from ``almost no chance'' to ``almost certain'', which code maps to a high, medium or low band. Each event also records the processing run, the model call and the vocabulary release that produced it.

\subsection{Events are extracted per patient and revised by adding versions}
\label{sec:extraction}

Extraction runs per patient (Figure~\ref{fig:pipeline}a). The patient's new sources, comprising messages, sign-up answers and summaries of uploaded documents, are read in chronological order and in chunks of bounded size and a question and its answer are never split across chunks. Each chunk is classified by a relevance screening call as genuine patient content or as synthetic, test, automated, spam or unintelligible content; excluded chunks yield no events.

\begin{figure}[tbp]
\centering
\includegraphics[width=\textwidth]{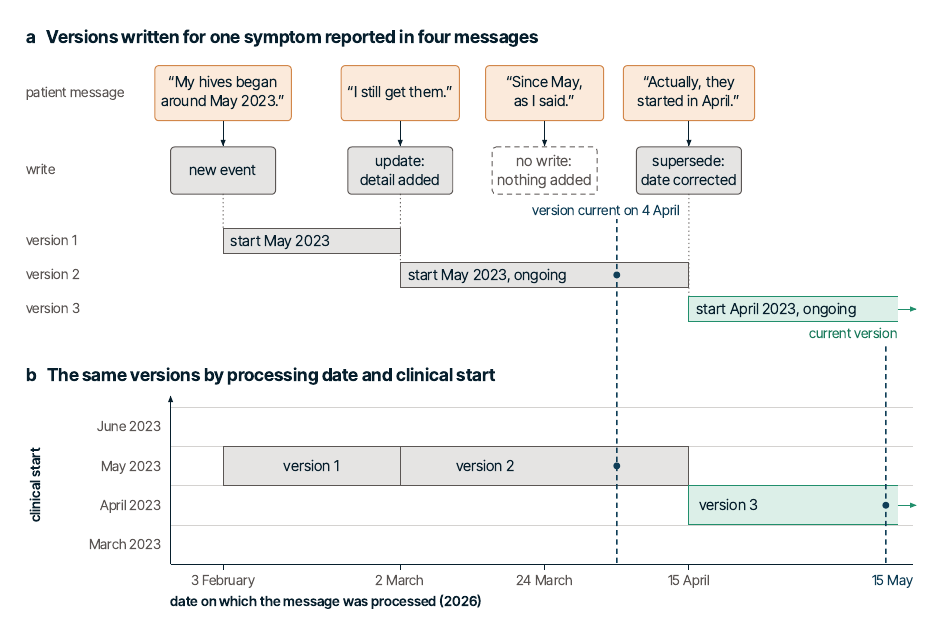}
\caption{\textbf{Versions of one event.} A fictional example with the patient of Figure~\ref{fig:pipeline}b. (\textbf{a})~Four messages about one symptom and the write that each causes: a new event, an update that adds detail, no write for a restatement and a superseding version that corrects the date. Each bar spans the time during which that version was the current one. (\textbf{b})~The same versions by the date on which the message was processed, which is when a version becomes current (horizontal) and the clinical start of the symptom (vertical). The height of a box is the date range of the clinical start, one month here. The horizontal axis is to scale. The dashed lines mark the versions current on 4~April and on 15~May. An expiry, which ends an event without a successor, is not shown.}
\label{fig:versions}
\end{figure}

As mentioned above, the events are stored as an append-only log, meaning the values are never overwritten (Figure~\ref{fig:versions}) and instead all versions are kept, with a flag informing the system about which of the events is the current one.

Incoming information is therefore handled in one of four ways, depending on whether a version of the event is already stored. A \emph{new}, never before seen event is captured as is. An \emph{update} is an additive operation that only enhances information of an existing event, for example by adding or narrowing a date within its stored range or stating that an episode is still ongoing. A \emph{supersede} operation, on the other hand, is the transformative change of an event, such as a moved date or a changed status. Finally, an \emph{expiry} retires an event that the patient took back by saying that it actually never happened. A restatement that adds nothing writes no new version (Figure~\ref{fig:versions}a). Every version carries the interval during which it was the current one, so the current state of a patient's record is read from the active versions while the history of what the patient said and when remains reconstructable (Figure~\ref{fig:versions}b).

\subsection{Event relations and voice fragments expand the limits of structured data capture}
\label{sec:relations}

There is only so much that a single event's payload can capture and capturing relationships between concepts and events has long been done with graph-based data structures in the medical field \citep{zhang2025biokg}. Relations connect facts to each other, for example a drug being stopped because of a side effect or a specific treatment interacting with another medication (Figure~\ref{fig:pipeline}b).

Experience that is not a clinical fact, such as opinions, needs, perceptions, access and reimbursement problems, is recorded separately as \emph{voice fragments}. Each fragment carries one topic from the vocabulary, the patient's statement, a reworded first-person version of it and links to the events it is about, if any.

\subsection{Journeys are derived from a series of timed milestone events}
\label{sec:journeys}

The central output of our system is the comprehensive medical journey of a patient. Such journeys are derived per patient and condition (Figure~\ref{fig:pipeline}b). The vocabulary defines the journey milestones, among them symptom onset, diagnostic work-up, misdiagnosis, hospitalisation and the transitions between them. A model call proposes which events of the record support which milestone and a deterministic validator settles the proposal against the patient's whole record. 

Deriving a consistent timeline from unstructured free text is in itself a challenge. For the patient journey, durations are computed from all temporal information in a patient's record, expressed as constraints between days: the day on which each fact was told, the date ranges of the events themselves and the lengths, overlaps, order and gaps that the patient stated. These constraints together form a simple temporal network \citep{dechter1991temporal}. They are added in order of reliability and a constraint that contradicts those already accepted is left out and marks the affected event as conflicted. The earliest and the latest possible day of every event then follow as shortest paths in the network and the duration between two milestones, such as symptom onset to diagnosis, is a range in days. Importantly, either side of the date range can remain unknown.

\subsection{Outputs are aggregated over cohorts}
\label{sec:outputs}
\label{sec:egress}

\begin{figure}[tbp]
\centering
\includegraphics[width=\textwidth]{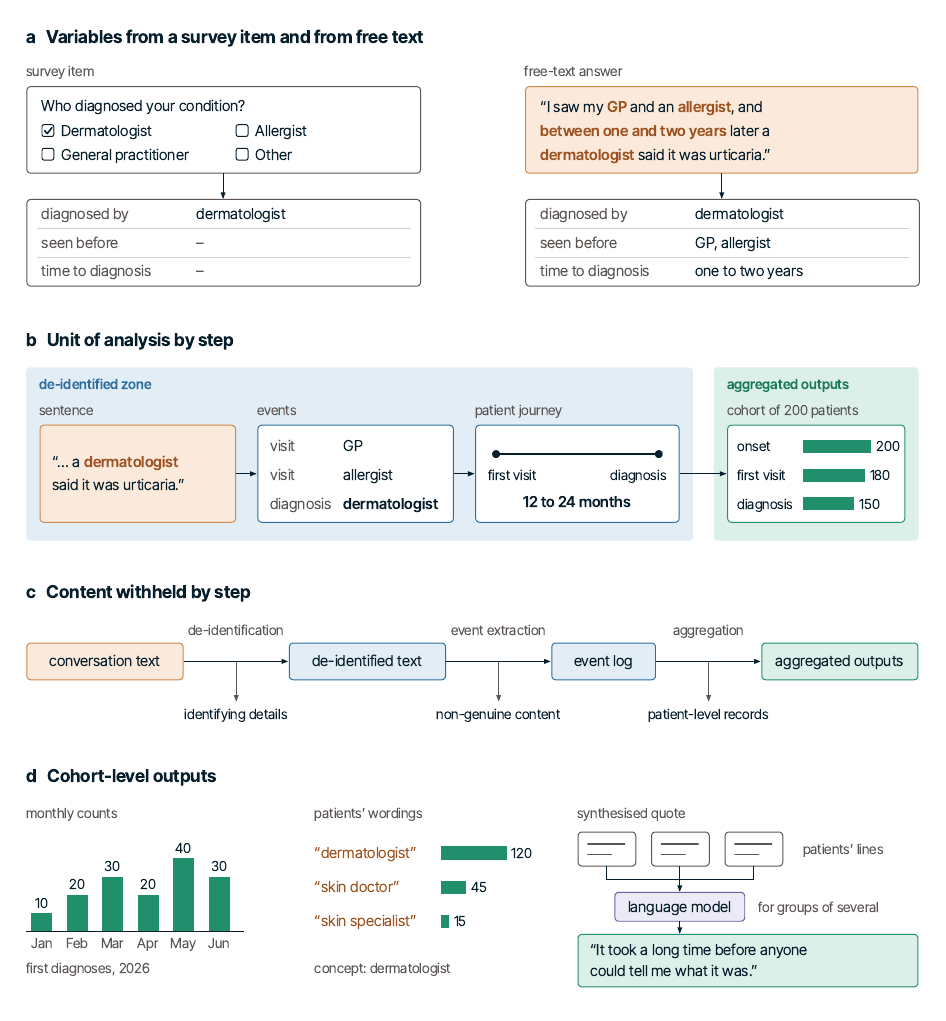}
\caption{\textbf{From one answer to aggregated outputs.} Fictional examples; all counts are illustrative. (\textbf{a})~Variables obtained from a closed survey item and from one free-text answer to the same question. (\textbf{b})~Unit of analysis at each step: a sentence, here the answer of (a) in shortened form, the events extracted from it, the journey of one patient, in which a duration is a range and the cohort, here the number of patients with a recorded milestone out of 200; the aggregated outputs are drawn apart because only they leave the de-identified zone. (\textbf{c})~Content withheld: identifying details and the original-language text at de-identification; synthetic, test, automated, spam and unintelligible content at event extraction; individual statements and patient-level records at aggregation. (\textbf{d})~Cohort-level outputs: monthly counts of first diagnoses, here by the month in which they were first told; the wordings that patients use for one concept, with the number of patients who used each; and a quote that a language model writes from the lines of more than one patient, only for a group of several patients.}
\label{fig:aggregation}
\end{figure}

Free-text-based interviewing can produce very dense outputs (Figure~\ref{fig:aggregation}a). Because of that and with enough degrees of freedom per patient, a comprehensive picture of a patient can be assembled, purely based on the structured, clinically relevant real-world data that we extract. Thus, any analyses or partner-facing outputs are made available only in a heavily processed, aggregated and strictly controlled form (Figure~\ref{fig:aggregation}b). 

Content is filtered out for data quality reasons and withheld for patient privacy protection at every step of the way: identifying details and the original-language text at de-identification, content that is not genuine patient content at event extraction and individual statements and patient-level records at aggregation (Figure~\ref{fig:aggregation}c).

The cohort-level outputs are counts, patients' wordings and synthesised text (Figure~\ref{fig:aggregation}d). Counts give the number of patients of a cohort who reached each milestone and the monthly numbers of the first occurrences of clinical events, of changes of drug regimen, of voice topics and of the questions patients ask. Patients' wordings for a concept are listed with the number of patients who used each, next to the standard name of the concept. Aggregated synthesised text is written by a language model from the reworded statements of the patients' voice fragments and the evidence quotes of their events. For each cohort and milestone it writes a small number of first-person quotes and for each voice topic quotes and a short insight.

Business partners receive these aggregated outputs only \citep{mhprivacy2026} and no individual patient message is displayed to them. A minimum aggregation threshold applies to what is released. It is chosen so that individuals cannot be identified by means reasonably likely to be used, and it depends on the kind of output. Results that partners can filter or query freely, such as the counts of patients per milestone and the tables of patients' wordings, are withheld below it, so that a combination of filters (for example disease, treatment and region) does not display a figure for a group smaller than the threshold. Synthesised text is written only for groups of several patients and each quote must draw on more than one. Monthly counts over a whole cohort are released as counted. The threshold applies the logic of $k$-anonymity \citep{sweeney2002kanon} as a minimum cell size and complements de-identification, pseudonymisation and the rewording of text. In empirical analyses that cite this methodology, any subgroup, intersection or category below the threshold stated in that analysis is suppressed, collapsed into an adjacent category or reported only within a residual ``other'' category that itself meets the threshold.

\FloatBarrier
\subsection{The event log maps to object-centric event logs}

Because every fact is a typed event linked to a patient, to the conditions it concerns, if any, and to the evidence it came from, the log can be mapped to the object-centric event log standard OCEL~2.0 \citep{berti2024ocel}, in which patients, journeys and treatment courses are objects whose behaviour can be analysed over time. \citet{bala2026ocel} derive the requirements for such a mapping from the properties of patient-reported journeys, define it and apply it to a synthetic cohort of 280 patients with myasthenia gravis. The mapping produces two logs, one of the journey and one of its provenance. It keeps every fact as an object and creates an event only for a fact that occurred at a known time, so the 46.3\% of facts in that cohort that are negated, intended or undated are retained without an event. Uncertain time and the relations between facts are represented only in part. Process mining in healthcare has mostly been applied to the event data of hospital information systems \citep{rojas2016processmining}; the mapping makes its techniques applicable to journeys as patients report them.

\section{Ethical and Regulatory Framework}
\label{sec:ethics}

Patients give health data to a commercial service and the same data are later used for research. The service and the research are therefore governed separately.

\subsection{Legal basis for processing and data subject rights}

Health-related personal data are processed on the basis of the explicit consent of the account holder (Articles~6(1)(a) and~9(2)(a) GDPR), given in the application at sign-up. As set out in the consent screens and the published privacy notice \citep{gdpr2016,mhprivacy2026}, this covers processing to support the account holder in the application, the de-identification of the data, the sharing of anonymised insights with other patients and of anonymised, aggregated insights with healthcare companies and research about the disease concerned. Consent may be withdrawn at any time without affecting the lawfulness of processing before withdrawal. The privacy notice, which contains jurisdiction-specific sections, describes how data subjects exercise their rights under the GDPR, including the right to lodge a complaint with a supervisory authority, and gives the contact details of the Data Protection Officer \citep{mhprivacy2026}.

\subsection{Ethics review}
\label{sec:ethicsapproval}

Primary data collection takes place under the consent given in the application. Research use of the resulting data is governed separately, under a research protocol assessed by a competent research ethics committee.

The Ethics Committee of the Landes\"arztekammer Brandenburg (State Chamber of Physicians of Brandenburg, Germany) considered the research protocol \emph{Patient-reported experiences, symptom burden, treatment effects and quality of life in chronic immune-mediated, inflammatory, fibrotic, oncological and cardiometabolic diseases: a longitudinal analysis of pseudonymised health-related conversational data} (title translated from the German original; protocol code SH\_1\_2026; committee reference 2026-72-BO-ff; study centre \textit{mama health} technologies GmbH, Potsdam) at its session of 15~June 2026 and raised no ethical or legal objections to the conduct of the research project. Revised documents addressing the committee's advisory notes were submitted and the committee confirmed on 8~July 2026 that the notes had been implemented as required. The favourable opinion covers the longitudinal analysis of pseudonymised health-related conversational data collected through the platform across the disease groups named in the protocol title. The research follows the ethical principles of the Declaration of Helsinki \citep{wma2024helsinki}. A data protection impact assessment for the processing has been completed.

Downstream empirical analyses drawing on platform data are conducted under this opinion where their research question falls within the assessed protocol; analyses falling outside it are submitted for separate review where required. The present methods paper describes the platform and its methodology and reports no patient-level analysis of its own.

\subsection{Safety and escalation}
\label{sec:safety}

The platform is an educational tool and is not intended for the diagnosis, treatment, prevention or mitigation of disease \citep{mhprivacy2026}. A written self-harm and suicidal-ideation policy defines how the agent responds when a patient's messages indicate a risk to their safety: support takes priority over the interview, the agent does not discuss methods and it points the patient to crisis resources. Decisions on any emergency action are reserved to qualified staff and are never taken by the AI.

\section{Discussion}
\label{sec:discussion}

Patient experience has so far been collected either in depth from few patients or at scale in a format fixed in advance. The platform described here collects it in depth from many patients and follows them over time. Its design gives an interview that is open and yet covers a defined set of topics, a reason for patients to return that does not depend on payment and data that can be traced from a released count back to the words a patient wrote.

\subsection{The platform joins the depth of an interview with the reach of a patient community}

Among the established approaches, interviews give the greatest depth per participant but cost the most, while social media listening surfaces many concepts but cannot ask a follow-up question \citep{humphrey2017comparison}. Structured patient platforms reach large communities and follow members over time, but they are built around items defined in advance \citep{wicks2010plm,frost2008plm}. The platform keeps the follow-up question of the interview together with the reach and continuity of a community: every patient is interviewed in their own language, and their record grows each time they return. Regulators ask for this kind of evidence on how a disease and its treatment affect patients \citep{fda2020pfdd1,fda2022pfdd2}, and their frameworks count patient-generated data among the sources of real-world data \citep{fda2018rwe}. Because a disease has the same topics in every country and language, patient journeys can be compared across countries within one dataset. With routinely collected data the same comparison first requires access to separate national sources and their harmonisation \citep{ema2020bigdata}.

\subsection{Code keeps an open language-model interview complete and auditable}

Large language models have made open interviews feasible across diseases and languages. AMIE and PreA take medical histories for a single consultation \citep{tu2025amie,tao2026prea}, a personal health agent interprets an individual's wearable and medical-record data \citep{heydari2026pha} and AI-led interviews in economics give thematically rich answers and reach saturation in small samples \citep{chopra2023qualitative,geiecke2024conversations}. Language-model interviewers have also been found to score well on established quality measures while rarely eliciting participants' specific motives or personal examples \citep{cuevas2025qualitative}. The Focus Graph is built for this gap. The language model keeps the conversation natural, and code holds what is still to be learned, decides which topics apply to a patient, records an answer only after it has passed validation and determines when the interview is complete. The same topics are therefore put to every patient to whom they apply, and coverage can be computed for each patient and each cohort. Dates are held as ranges in a simple temporal network \citep{dechter1991temporal}, so the record keeps the uncertainty of a patient's memory instead of inventing precision, and a duration that contradicts the dates already known is clarified with the patient while they are still in the conversation.

\subsection{Patients take part because the conversation is useful to them}

When participation is paid, some respondents misrepresent themselves to qualify, and in rare populations a large share of respondents may be impostors \citep{chandler2017lie}. Patients on the platform take part without an honorarium because the companion is useful to them: it answers their questions from a curated, clinician-reviewed corpus with sources, keeps an overview of their condition and gives them a report of their own. A fuller and more accurate account makes the companion more useful, so the patient's interest and the quality of the evidence point in the same direction. Earlier computer agents kept people engaged over a month of near-daily use when they made small talk, showed empathy and kept continuity between conversations \citep{bickmore2005tochi,bickmore2005pec}, and the companion's acknowledgements and its memory of earlier conversations follow the same principles. An automated interviewer may also hear more than a person would: people disclose more to a virtual interviewer that they believe to be automated \citep{lucas2014computer,lucas2017reporting}, and many patients withhold information from their clinicians \citep{levy2018nondisclosure}. Patients can talk at any time and come back when something changes, and the change becomes a new version of their story without their having to repeat it.

\subsection{Partners receive continuous evidence that can be traced and compared across countries}

For partners in research and industry the methodology changes how patient evidence is obtained. Interviews run on demand and many at the same time, a new disease area is added by curating a configuration instead of setting up a new study and the companion phase follows the same patients forward without re-recruitment. Every event cites the de-identified text it was extracted from and keeps its history of versions, so a figure can be traced back to patients' words and the state of the record on any past date can be reconstructed \citep{snodgrass1985time}. Because the log maps to the object-centric event log standard OCEL~2.0 \citep{berti2024ocel,bala2026ocel}, process-mining methods developed for hospital data \citep{rojas2016processmining} become available for journeys as patients report them, and the typed relations between events allow the record to be extended into a knowledge graph of the kind already used to link biomedical knowledge \citep{zhang2025biokg}. Privacy is part of this path: research uses de-identified data only, the link to identities stays in a separate zone and partners receive aggregated outputs released above a minimum number of patients \citep{sweeney2002kanon}. Partners thus obtain continuous evidence that can be compared across countries and audited, without access to any individual patient.

\subsection{The evidence describes the patients who use the platform, in their own words}

The evidence has the limits of its source. Patients who use a digital companion may differ from the general patient population, for example in digital literacy, age and disease severity, and the cohort in each country reflects how patients found the platform there; an analysis therefore states its target of inference and describes or adjusts for the composition of the cohorts it compares. Reports are subject to the recall and reporting biases of patient-reported data \citep{stull2009recall}, and a diagnosis is reported by the patient. Date ranges and clarifying questions make these uncertainties visible but do not remove them. Language models can produce unsupported output \citep{ji2023hallucination}; validation in code and the quote that every event cites confine where an error can enter the record and allow it to be checked. The platform collects open conversational data and complements established instruments, which remain the better choice where a study needs validated psychometric scores or a controlled design.

This paper is the methodological reference for a series of disease-specific observational studies that describe real-world patient journeys in patients' own words and compare them across countries and subgroups. Further work will compare platform measurements with established questionnaire instruments on matched cohorts, apply object-centric process mining to the journeys of real patients \citep{bala2026ocel} and test variants of the interviewer policy, including educational nudging.

\section{Conclusion}
\label{sec:conclusion}

We have described an end-to-end methodology for collecting longitudinal real-world data from patients through an AI-moderated, on-demand conversational platform. Patients tell their story in their own words, add documents and return over time; the companion gives them a reason to do so that does not depend on payment, and the Focus Graph keeps the open interview on the same pre-specified topics in every country. The resulting event log keeps the provenance of every fact, follows each patient's journey as it continues and can be extended into a knowledge graph. With this publication we make the \emph{mama health} approach to collecting and processing patient data transparent to patients and partners alike, and we hope that it encourages further work on the real-world experience of patients, which conventional research methods capture only in part.

\section*{Acknowledgements}
We thank the patients who have shared their experiences through the platform, the patient associations and partners who have shaped the methodology in operational use and the engineering, data and clinical teams at \textit{mama health} technologies GmbH.

\section*{Funding}
This work was funded in full by \textit{mama health} technologies GmbH. No external funding was received.

\section*{Conflicts of interest}
This paper was prepared by employees of \textit{mama health} technologies GmbH, which operates the platform described in this paper; some of them hold shares in the company. The methodology described is the subject of a pending patent application.

\section*{Data and code availability}
Patient-level conversational data cannot be shared: they are personal data, such sharing is not covered by the consent under which they were collected and their release would be incompatible with the privacy policy of the platform. Aggregate results supporting empirical analyses that use this methodology are reported in the corresponding papers under the release rules of the platform. The platform software, prompts and disease-area configurations are proprietary and are not available. Event logs of a synthetic cohort of 280 patients and the mapping to OCEL~2.0 are public in the replication package of \citet{bala2026ocel}.

\bibliography{references}

\end{document}